\documentclass[11pt]{article}
\usepackage[margin=1in]{geometry}
\usepackage{setspace}
\usepackage{chngcntr}

\usepackage{graphicx}
\usepackage{lscape}
\usepackage{fancyhdr, color}
\usepackage{amsmath, amsfonts}
\usepackage{bm} 
\usepackage{natbib}
\usepackage{epsfig}
\usepackage{float}

\usepackage{enumerate}
\newcommand{\cip}{\mbox{$\perp\!\!\!\perp$}}
\newtheorem{defn}{Definition}[section]

\newtheorem{assu}[defn]{Assumption}

\title{Inverse Probability of Censoring Weights under Missing Not At Random with Application to Long-term CD4 Outcomes in People Living with HIV in Kenya}

\author{\small Judith J.~Lok$^{1,*}$,
Dustin J.~Rabideau$^{2}$, Ronald J.~Bosch$^{3}$, and
Constantin T.~Yiannoutsos$^{4}$\\
\small $^{1}$Department of Mathematics and Statistics, Boston University, Boston, MA, USA; jjlok@bu.edu\\
\small $^{2}$Biostatistics, Massachusetts General Hospital, Mass General Brigham, Boston, MA, USA;\\
Department of Medicine, Harvard Medical School, Boston, MA, USA\\
\small $^{3}$Center for Biostatistics in AIDS Research, Harvard T.H.~Chan School of Public Health,\\ 
Boston, MA, USA\\
\small $^{4}$Department of Epidemiology and Biostatistics, Graduate School of Public Health and Health Policy,\\ 
City University of New York, New York, NY, USA}

\begin{document}



\maketitle

\begin{abstract}
Dropout is Missing Not At Random (MNAR) when the prognosis of patients after dropout is different from the prognosis of patients in follow-up with the same observed characteristics just prior to the dropout time. Analyzing MNAR data is complicated. Often, bounds and sensitivity analyses are the only options. We propose a method to obtain point estimates for the trajectory of a mean or median over time when dropout is MNAR, if ``outreach'' data are available: additional data on a subsample of patients lost-to-follow-up, successfully located afterwards. We propose an extension of Inverse Probability of Censoring Weighting to this setting, IPCW-MNAR. We test IPCW-MNAR in a simulation study, and compare IPCW-MNAR with traditional IPCW in both MNAR and MAR simulated data. We illustrate IPCW-MNAR by estimating the response to antiretroviral treatment (ART) among people living with HIV in sub-Saharan Africa. The available data are MNAR: more patients in the outreach sample died or were off treatment shortly after dropout than expected on the basis of their initially observed covariates, in part because of limited access to ART outside the program evaluated. Taking MNAR into account leads to downward adjustments of the response to ART.\\
\end{abstract}


\section{Introduction}

In many longitudinal studies, there are missing data because not everyone is followed until the end of the study. Analyses often assume that dropout is noninformative. In the case of Kaplan-Meier curves, noninformative dropout means that the probability of dropout at any given time depends only on the grouping variable, and not further on the prognosis of the patients. In the case of a Cox proportional hazards model, it means that the probability of dropout at any given time depends only on the baseline covariates included in the hazards model, and not further
on the prognosis of the patients.

Other analyses relax noninformative dropout, and assume Missing At Random (MAR): the probability of dropout at any given time may depend on accumulating data observed in the past, but not further on the prognosis of the patients. In many cases, MAR is a reasonable assumption. Under MAR, one can use Inverse Probability of Censoring Weighting (IPCW), first proposed by \cite{RRZ}, to represent patients who drop out by patients with similar observed characteristics who are still in follow-up. ``Similar'' here is based on the last measured treatment and covariate history while patients were still on follow-up. 

In some settings, even assuming MAR is not reasonable. This is the case in our motivating example, where we estimate CD4 count trajectories in a cohort of People Living with HIV (PLHIV) starting antiretroviral treatment (ART) in sub-Saharan Africa. It is well documented that in this setting, people who are lost to follow-up have a worse prognosis than people with the same observed characteristics still in follow up (\cite{Anetal2009}, \cite{Cutsem}, \cite{EggerNomogramPM}). Missingness additionally depends on whether a person is alive or dead, and on or off ART, at the time of the first missed visit. It leads to data that are Missing Not At Random (MNAR, \cite{MNARRubin}, \cite{Tsiatis}): people on and off follow-up with the same observed characteristics have a different prognosis with respect to the outcome of interest. Ignoring this by assuming MAR leads to bias. In many cases, with MNAR data one can only do sensitivity analyses (\cite{RRS, Scharf}). E.g., recently \cite{bakoyannis2025robustness} proposed a sensitivity analysis for the proportional cause-specific hazards model that accommodates MNAR. Their sensitivity parameter quantifies the association between missingness and the unobserved cause of failure.

With traditional IPCW, when a patient drops out, their weight is distributed among ``similar'' patients, with ``similar'' based on their last measured covariate and treatment history while on follow-up. The patients on study then represent themselves and (parts of) patients who are lost to follow-up. In our MNAR setting, the distribution of the outcome in patients who are lost to follow-up versus in patients who are still in follow-up may be different, even if their observed past treatment and covariate history is the same. Missingness additionally depends on whether a patient is on or off treatment at the time of the first missed visit. This is informative for the outcome of interest, the subsequent CD4 count. Thus, patients who are on follow-up may not be ``similar'' to patients who are lost to follow-up with the same observed past
treatment and covariate history. Ignoring this by applying methods assuming MAR leads to bias.

To circumvent this problem, previous efforts in estimating mortality rates among these patients have exploited outreach information: information on the vital status collected among a subgroup of those lost to follow-up, who were outreached and successfully located after dropout (\cite{YiannoutsosP1}, \cite{Anetal2009}, \cite{MSF2012}). These methods use double sampling (e.g., \cite{FR2001}), representing patients who are lost to follow-up by those who remain on observation by including a constant weight informed both by the dropout rate and the mortality rate in the patients located through outreach.

This article shows how IPCW can be modified to estimate longitudinally observed measures when data are MNAR, by using patient outreach information. Traditional IPCW uses only information observed for all patients in the censoring model. For patients still in the study, IPCW-MNAR estimates the percentage of patients who drop out with ``similar'' treatment and patient characteristics, by additionally taking into consideration data collected during the \emph{next} visit, as well as information obtained from the outreach encounters (vital status and, among patients found alive, treatment status). Thus, the resulting IPCW-MNAR estimates how many patients not on observation should be represented by each patient still in follow-up, based on both survival and treatment status at the time of the first visit after dropout. 

We show that IPCW-MNAR leads to estimators that are consistent and asymptotically normal. 

This article is organized as follows. Section~\ref{motivation} introduces the data that motivated our investigation of analyses under MNAR. Section~\ref{setting} describes the setting and notation. Section~\ref{review} reviews IPCW under MAR. Sections~\ref{IPCWMNAR1} and~\ref{on} introduce IPCW-MNAR. 
Section~\ref{simulations} presents a simulation study that assesses both the magnitude of possible bias when MNAR data are analyzed with IPCW-MAR and shows the improvement in estimation resulting from use of IPCW-MNAR. Section~\ref{application} presents the results of the analysis of the longitudinal CD4 count data from a large cohort of PLHIV cared for in sub-Saharan Africa, where outreach data are available. Section~\ref{Discussion} concludes with a discussion.

\section{Motivating data: CD4 count trajectories in People Living with HIV in sub-Saharan Africa}
\label{motivation}

We estimate CD4 count responses over time after antiretroviral therapy (ART) start using the USAID-AMPATH data. The data cover a large cohort of 25,260 People Living with HIV (PLHIV) receiving care and first starting ART at the United States Agency of International Development Academic Model Provising Access To Healthcare (USAID-AMPATH) in western Kenya, a large care and treatment program. USAID-AMPATH is an observational study of data collected as part of routine clinical care. The available data cover patient information from late November 2001 to mid October 2008, with the first ART initiation in March 2004. In addition to this routinely-collected information, USAID-AMPATH has instituted a major patient outreach effort to find as many PLHIV as possible who were initially lost to follow up. Until the Discussion, the subset of PLHIV ultimately found through outreach will be assumed to be a representative -- random -- sample of those lost to follow-up. In this outreach sample, the vital status is known, at least up to the point of the outreach encounter. In estimating longitudinal CD4 count trajectories after ART start we want to ensure that differential dropout, particularly among the sickest PLHIV, is incorporated into the analysis. 

\cite{LokAIDS} studied the survival-incorporated median CD4 count trajectory over time in PLHIV starting ART in the United States. Their scenario~1 focused on the prognosis of PLHIV under the counterfactual scenario that one would have somehow collected everyone's outcomes. The estimated CD4 count trajectories over time were adjusted for the fact that both dropout and mortality are likely higher among the sickest PLHIV. Consequently, a simple median in PLHIV under observation may substantially overestimate CD4 count response to ART. \cite{LokAIDS} also investigated 
a scenario~2, addressing the benefit of uninterrupted ART, as previous studies (e.g., \cite{SMART}) have shown that ART interruptions are not beneficial. Both analyses assumed dropout was Missing At Random (MAR), and used IPCW to adjust for differential dropout.

The results from \cite{LokAIDS} do not carry over to PLHIV in resource-limited settings, for several reasons. 1.\ ART treatment access in our setting is different from that in the United States, and PLHIV in our context start ART at much lower CD4 counts than in the resource-replete setting. 2.\ Comorbidities are often different in resource-limited settings, possibly leading to differential prognosis. 3.\ Most importantly, PLHIV who discontinue participation in a care and treatment program in our setting cannot be assumed (as was done in \cite{LokAIDS}) to have the same mortality or ART access rates as PLHIV who attend their regularly scheduled clinic visits (\cite{MSF2012}, \cite{GengP1}). This is the essence of data Missing Not At Random (MNAR, \cite{MNARRubin}, \cite{Tsiatis}): PLHIV on follow-up and PLHIV off follow-up with the same observed characteristics have a different prognosis with respect to the outcome of interest. In this application, ignoring MNAR and applying methods based on MAR leads to bias: likely a substantial overestimation of CD4 count trajectories over time.

This article extends the methods applied in \cite{LokAIDS} to the MNAR setting. Scenario~1 considers the survival-incorporated median CD4 count over time ``had we somehow been able to collect all outcomes for all PLHIV starting ART''. Since treatment status is not available in the outreach sample, a sensitivity analysis assumes that ART access among those who dropped out and are alive at the time of the first missed visit is a fraction of that among PLHIV remaining on observation with the same characteristics. Current patient outreach data (\cite{GengLancetHIV}), to be published in a future report, include formal randomization of those outreached among the dropouts, and additional questions during the outreach encounter ascertaining treatment status, in PLHIV found alive by outreach. 

Scenario~2 considers median CD4 counts over time ``had all PLHIV starting ART remained in care and on ART throughout''. Scenario~2 analyses need only the vital status of patients in the outreach sample, since for scenario~2 only PLHIV on treatment will represent PLHIV who were lost to follow-up. 

\section{Setting and notation}\label{setting}

We focus on survival-incorporated median CD4 count trajectories over time in PLHIV in scenario~1, ``had we been able to collect all outcomes for all PLHIV starting ART,'' and scenario~2, ``had all PLHIV starting ART remained in care and on ART''. The theory also applies to other outcomes and scenarios.

The data are assumed to be discrete, with visits $k=0,\ldots, K$. The subscript~$i$ for patient~$i$ is suppressed for notational convenience. Let $L_k$ be the patient characteristics and outcomes at visit~$k$, and $\overline{L}_k=(L_0, L_1,\ldots, L_k)$ the history of patient characteristics and outcomes until visit~$k$. Let $A_k$ be the treatment observed at visit~$k$ for the interval between visits~$k$ and~$k+1$, based on patient characteristics and outcomes  $\overline{L}_k$ at visit~$k$ and possibly also on whether a patient is in care at visit~$k$. Let $\overline{A}_k=(A_0,\ldots,A_k)$ be the treatment history. Let $D_k=1$ if a patient died at or before visit $k$ and $D_k=0$ otherwise. 

Suppose that the true parameters could be estimated from the ``full data'': all data until time~$K$ had there been no loss to follow-up. The full covariate and outcome information for a patient is $\overline{L}_K$. Their full treatment information is $\overline{A}_{K-1}$ (recall that $A_k$ is the treatment observed at visit~$k$ for the interval between visits~$k$ and~$k+1$, and the outcome is measured at visit~$K$). $\psi$ is the parameter of interest, with true value $\psi^*$. Suppose that we have unbiased estimating equations for the parameter $\psi$ based on the full data $(\overline{L}_K,\overline{A}_{K-1})$ until visit~$K$ of an iid sample of size~$n$, of the form $P_nQ(\overline{L}_K,\overline{A}_{K-1};\psi)=0$. $P_n$ indicates the
empirical average over all patients, and we assume that $Q(\overline{L}_{Ki},\overline{A}_{K-1i},\psi)$ only depends on patient~$i$ and has expectation $0$ for the true~$\psi^*$. E.g., in the case of the median CD4 count at visit~$K$, the estimating equation would be $\frac{1}{n}\sum_{i=1}^n (1_{CD4_{Ki}\leq \psi}-\frac{1}{2})=0$, with $CD4_{Ki}$ the CD4 count at visit~$K$ of patient~$i$. 
For more about estimators solving unbiased estimating equations see
e.g.~\cite{Vaart}. 

Due to dropout, not all this information is collected on all patients. Let $C_k=0$ if a patient is still in follow-up in the initial sample at visit $k$, and $C_k=1$ otherwise, and assuming monotone missingness (if $C_k=1$ then $C_j=1$ for $j>k$). The chronological order is $L_0$, $A_0$, $C_1$, $D_1$, $L_1$, $A_1$, $\ldots$. The patients in the outreach sample are assumed to be a random subset of the patients who dropped out from the first sample. This assumption is explored further in Discussion Section~\ref{Discussion}.

\section{Inverse Probability of Censoring Weighting under Missing At Random}\label{review}

The mathematics and intuition behind Inverse Probability of Censoring Weighting (IPCW) has been investigated by, among others,~\cite{RRZ} for binary outcomes, \cite{Cole}, and~\cite{Michaelsafe}. We provide a sketch. $P_nQ(\overline{L}_K,\overline{A}_{K-1};\psi)=0$ are unbiased estimating equations for $\psi^*$, so unbiased estimating equations result based on 
\begin{equation}\label{EEcens}
E\left(\frac{1_{C_K=0}}{P(C_K=0|\overline{L}_K,\overline{A}_{K-1})}Q(\overline{L}_K,\overline{A}_{K-1};\psi^*)\right)=0.
\end{equation}
For this to hold, Positivity is needed:
\begin{assu}\label{POS}{\emph{(Positivity)}}.
$P\left(C_K=0|\overline{L}_K,\overline{A}_{K-1}\right)>0$ {\rm for all possible} $(\overline{L}_K,\overline{A}_{K-1})$.
\end{assu}
Under Positivity, no matter what a patient's full data are, there is a positive probability of observing their full data. Without Positivity, one might be dividing by zero.

Equation~(\ref{EEcens}) can be understood under Positivity by conditioning on $(\overline{L}_K,\overline{A}_{K-1})$:
\begin{eqnarray*}
\lefteqn{E\left(\frac{1_{C_K=0}}{P(C_K=0|\overline{L}_K,\overline{A}_{K-1})}Q(\overline{L}_K,\overline{A}_{K-1};\psi^*)\right)}\\
&=&E\left(E\left[\frac{1_{C_K=0}}{P(C_K=0|\overline{L}_K,\overline{A}_{K-1})}Q(\overline{L}_K,\overline{A}_{K-1};\psi^*)|\overline{L}_K,\overline{A}_{K-1}\right]\right)\nonumber\\
&=&E\left(\frac{1}{P(C_K=0|\overline{L}_K,\overline{A}_{K-1})}Q(\overline{L}_K,\overline{A}_{K-1};\psi^*)E\left[1_{C_K=0}|\overline{L}_K,\overline{A}_{K-1}\right]\right)\nonumber\\
&=&E\left(Q(\overline{L}_K,\overline{A}_{K-1};\psi^*)\right)=0.
\end{eqnarray*}

The probability in equation~(\ref{EEcens}) can be re-written as
\begin{equation}\label{weighteqn}
P(C_K=0|\overline{L}_K,\overline{A}_{K-1})=\prod_{k=1}^KP\left(C_k=0|\overline{L}_K,\overline{A}_{K-1},C_{k-1}=0\right).
\end{equation}
Now consider the case of data that are Missing At Random (MAR, \cite{MNARRubin}):
\begin{assu} \label{MAR} \emph{(Missing At Random (MAR)).}
$C_{k}
\cip (\overline{L}_K,\overline{A}_{K-1})|\overline{L}_{k-1},\overline{A}_{k-1}, C_{k-1}=0$.
\end{assu}
Under MAR, since dropout may only depend on past observed information, the probability in equations~(\ref{EEcens}) and~(\ref{weighteqn}) can be re-written as
\begin{equation}
P(C_K=0|\overline{L}_K,\overline{A}_{K-1})
=\prod_{k=1}^KP\left(C_k=0|\overline{L}_{k-1},\overline{A}_{k-1},C_{k-1}=0\right).\label{simpleP}
\end{equation}
The inverse of this expression is the IPCW weight. A common interpretation of IPCW weights is that the weight of patients who dropped out is distributed over ``similar'' patients in follow-up, with ``similar'' determined at the last observed visit (based on $(\overline{L}_{k-1},\overline{A}_{k-1})$). One can stack the resulting estimating equations based on equations~(\ref{EEcens}) and~(\ref{simpleP}) with the estimating equations used to estimate the weights. Extensive theory on unbiased estimating equations (see e.g.~\cite{Vaart}) can then often be used to derive consistency and asymptotic normality of the estimators. 

\section{IPCW-MNAR scenario~1: Had everyone been observed somehow}\label{IPCWMNAR1}

This section describes estimating CD4 count trajectories over time in western Kenya under the counterfactual scenario where we would somehow have information on all PLHIV over the entire time range, the first scenario considered for the US setting in \cite{LokAIDS}. In resource-limited settings, PLHIV lost to follow-up are more likely to have died, or be alive but off ART, than PLHIV with the same characteristics still in follow-up, as reported e.g.\ by \cite{GengLancetHIV}. IPCW-MNAR provides consistent estimates of the CD4 count trajectory, by combining routinely collected data with the information in the outreach sample.

This section develops IPCW-MNAR. As for traditional IPCW, when a patient drops out, their weight is distributed among ``similar'' patients. However, with missingness being MNAR, ``similar'' is not only based on the last measured covariate and treatment history, but also on the treatment and survival status \emph{at the time of the first missed visit}. This additional information is not observed on all patients, but we show here that the distribution of this additional information can be used instead, and this distribution can be estimated from data collected through patient outreach.

If missingness is MNAR, the simplification of the probability of remaining uncensored in equation~(\ref{simpleP}) which occurs under MAR does not hold: dropout may also depend on patients' \emph{unobserved status at the time of dropout}. Equations~(\ref{EEcens}) and~(\ref{weighteqn}) however do not depend on MAR Assumption~\ref{MAR}. To estimate the factors in equation~(\ref{weighteqn}), start by fixing $k$. Assume that the information collected in the outreach sample includes whether patients were dead or alive, and on or off treatment, at the time of the first missed visit. This can easily be generalized to different outreach scenarios. Consider four types of patients: 1.\ Patients who died before visit~$k-1$. 2.\ Patients who died between visits~$k-1$ and~$k$. 3.\ Patients who were alive and on treatment at visit~$k$. 4.\ Patients who were
alive and off treatment at visit~$k$. The probabilities in equation~(\ref{weighteqn}) are derived for these four types of patients.

For patients of type~1, who died prior to visit $k-1$, they have been observed to die in the past if $C_{k-1}=0$, so $P\left(C_k=0|\overline{L}_K,\overline{A}_{K-1},C_{k-1}=0\right)=1$.

For patients of type~2, who died between visits $k-1$ and $k$,
\begin{eqnarray*}
P\left(C_k=0|\overline{L}_K,\overline{A}_{K-1},C_{k-1}=0\right)
&=&P\left(C_k=0|\overline{L}_K,\overline{A}_{K-1},C_{k-1}=0,D_k=1\right)\\
&=&P\left(C_k=0|\overline{L}_{k-1},\overline{A}_{k-1},C_{k-1}=0,D_k=1\right)\\
&=&\frac{P\left(C_k=0, D_k=1|\overline{L}_{k-1},\overline{A}_{k-1},C_{k-1}=0\right)}{P\left(D_k=1|\overline{L}_{k-1},\overline{A}_{k-1},C_{k-1}=0\right)},
\end{eqnarray*}
The second equality uses that if a patient died between visits~$k-1$ and~$k$, $(\overline{L}_{k-1},\overline{A}_{k-1})$ is their only covariate and treatment information, even in the full data. The expression in the numerator is estimated from data collected in the first round (i.e., among patients on observation):
\begin{eqnarray*}\lefteqn{P\left(C_k=0, D_k=1|\overline{L}_{k-1},\overline{A}_{k-1},C_{k-1}=0\right)}\\
&=&P\left(C_k=0|\overline{L}_{k-1},\overline{A}_{k-1},C_{k-1}=0\right)P\left(D_k=1|C_k=0, \overline{L}_{k-1},\overline{A}_{k-1}\right).
\end{eqnarray*}
The expression in the denominator is estimated from a combination of data collected in the first round and during outreach, by conditioning on $C_k$:
\begin{eqnarray*}
\lefteqn{P\left(D_k=1|\overline{L}_{k-1},\overline{A}_{k-1},C_{k-1}=0\right)}\\
&=&\bm{P\left(D_k=1|C_k=1,\overline{L}_{k-1},\overline{A}_{k-1},C_{k-1}=0\right)} P\left(C_k=1|\overline{L}_{k-1},\overline{A}_{k-1},C_{k-1}=0\right)\\
&&+P\left(D_k=1|C_k=0,\overline{L}_{k-1},\overline{A}_{k-1},C_{k-1}=0\right)P\left(C_k=0|\overline{L}_{k-1},\overline{A}_{k-1},C_{k-1}=0\right).
\end{eqnarray*}
The first of these probabilities, shown in bold, the probability that a patient who has been lost to follow-up is dead, is estimated from the outreach data. The other three probabilities, involving  rates of loss to follow-up and mortality among patients on observation, is estimated from data collected in the first round.

For patients of type 3, alive and on treatment at visit~$k$,
\begin{equation*}
P\left(C_k=0|\overline{L}_K,\overline{A}_{K-1},C_{k-1}=0\right)
=P\left(C_k=0|\overline{L}_K,\overline{A}_{K-1},C_{k-1}=0,D_k=0,A_k=1\right).
\end{equation*}
To evaluate this probability, IPCW-MNAR makes the assumption that the probability of dropout \emph{in those alive} depends on $(\overline{L}_K,\overline{A}_{K-1})$ only through \emph{past} covariates and treatments \emph{and current treatment}, so, on $(\overline{L}_{k-1},\overline{A}_k)$:
\begin{assu}\label{MNAR1}\emph{(Missing Not At Random (MNAR) version~1)}.
\begin{equation*}C_k\cip (\overline{L}_K,\overline{A}_{K-1})|\overline{L}_{k-1},\overline{A}_{k-1},C_{k-1}=0,D_k=0,A_k.
\end{equation*}
\end{assu}
Assumption~\ref{MNAR1} relaxes MAR Assumption~\ref{MAR} in that the probability of dropout may additionally depend on the survival status and treatment at the time of the first missed visit. 

Under MNAR Assumption~\ref{MNAR1}, for patients with $A_k=1$,
\begin{eqnarray*}
P\left(C_k=0|\overline{L}_K,\overline{A}_{K-1},C_{k-1}=0\right)
&=&P\left(C_k=0|\overline{L}_{k-1},\overline{A}_{k-1},C_{k-1}=0,D_k=0,A_k=1\right)\\
&=&\frac{P\left(C_k=0,D_k=0,A_k=1|\overline{L}_{k-1},\overline{A}_{k-1},C_{k-1}=0\right)}{P\left(D_k=0,A_k=1|\overline{L}_{k-1},\overline{A}_{k-1},C_{k-1}=0\right)}.
\end{eqnarray*}
For patients of type~3, the numerator is estimated from the data collected in the first round:
\begin{eqnarray*}
\lefteqn{\hspace*{-1cm}P\left(C_k=0,D_k=0,A_k=1|\overline{L}_{k-1},\overline{A}_{k-1},C_{k-1}=0\right)}\\
&=&P\left(C_k=0|\overline{L}_{k-1},\overline{A}_{k-1},C_{k-1}=0\right)P\left(D_k=0|C_k=0,\overline{L}_{k-1},\overline{A}_{k-1}\right)\\
&&\hspace*{2ex}P\left(A_k=1|D_k=0,\overline{L}_{k-1},\overline{A}_{k-1},C_{k}=0\right).
\end{eqnarray*}
The denominator is estimated from a combination of the data collected in the first round and through outreach:
\begin{eqnarray*}
\lefteqn{P\left(D_k=0,A_k=1|\overline{L}_{k-1},\overline{A}_{k-1},C_{k-1}=0\right)}\\
&=&\bm{P\left(D_k=0,A_k=1|\overline{L}_{k-1},\overline{A}_{k-1},C_{k-1}=0,C_{k}=1\right )}P\left(C_k=1|\overline{L}_{k-1},\overline{A}_{k-1},C_{k-1}=0\right)\\
&&+P\left(D_k=0,A_k=1|\overline{L}_{k-1},\overline{A}_{k-1},C_{k}=0\right)P\left(C_k=0|\overline{L}_{k-1},\overline{A}_{k-1},C_{k-1}=0\right).
\end{eqnarray*}
The first of these probabilities, shown in bold, involves the survival status and treatment among patients who are lost to follow-up at visit~$k$, and is estimated from the outreach data. The other three probabilities, involving loss to follow-up, survival status, and treatment among patients still on observation, is estimated from data collected in the first round. The first and third probability are usually estimated by first conditioning on $D_k=0$.

For patients of type~4, alive and off treatment at visit~$k$, 
the derivations are the same as for patients of type~3, replacing $A_k=1$ by $A_k=0$ throughout.

To incorporate truncation by death, instead of the median CD4 count in the survivors, we estimate the survival-incorporated median CD4 count, that is, the CD4 count threshold so that 50\% of patients are alive with a CD4 count above that threshold (\cite{LokAIDS}, \cite{xiang2023survival}; note that if patients are observed to die, they did not drop out). In the absence of dropout, the survival-incorporated median CD4 count can be estimated by assigning patients who died a CD4 count of -1 (or any other number below the lowest possible CD4 count of 0) for all visits $k$ after death for patients who died, and calculate the median in the resulting sample. If the probability of death is less than 50\%, the exact number imputed for those who died is irrelevant. The survival-incorporated median describes what happened to the ``average'' patient, with ``average'' interpreted as ``median'' rather than ``mean'', and with death ranked lower than any observed CD4 count among those alive. The survival-incorporated median CD4 count is useful for program evaluation, because it does not favor programs with a combination of high mortality and high CD4 counts among survivors.

Consistency and asymptotic normality for IPCW-MNAR for estimators $\hat{\psi}$ solving the resulting unbiased estimating equations often follow directly from the theory in \cite{Vaart}. For the survival-incorporated median CD4 count over time, the estimating equations are not smooth in the parameter $\psi$. However, under regularity conditions, consistency and asymptotic normality follow the same way as in \cite{xiang2024estimating} for MAR data.

The interpretation of IPCW-MNAR is similar to IPCW under MAR: the weight of censored patients is distributed over ``similar'' patients in follow-up, with ``similar'' here not only determined from the covariate and treatment history at the last visit, but also from whether a patient was dead, alive on treatment, or alive off treatment at the time of their first missed visit (the time of the outreach encounter). The difference with MAR: for patients lost to follow-up without outreach data, the information in the outreach sample is used to infer which percentage of them could be dead, alive and on treatment, or alive and off treatment, given their observed characteristics at the time they were last observed.

\section{IPCW-MNAR scenario~2: Had everyone remained in care and on treatment}\label{on}

This section describes the survival-incorporated median CD4 count trajectory under scenario~2, ``had everyone starting treatment remained in care and on treatment'', the second scenario considered for the US setting in \cite{LokAIDS}. The SMART study (\cite{SMART}) showed that ART interruptions are not beneficial. Thus, scenario~2 is of major clinical interest. The added relevance in resource-limited settings concerns questions of the cost effectiveness of interventions to increase the proportion of patients retained in care and on ART after ART initiation (versus other strategies, e.g., using these resources to initiate ART for more patients). 

For scenario~2, let $\overline{L}_K^{(1)}$ be the full (counterfactual) covariate and outcome data, the data had everyone remained in care and on treatment. Suppose as before that
we have unbiased estimating equations for the parameter $\psi^*$ based on the full counterfactual data had everyone remained on treatment, $\overline{L}_K^{(1)}$ until time $K$ of an iid~sample of size $n$, of the form $P_nQ(\overline{L}_K^{(1)},\psi)=0$ with $EQ(\overline{L}_K^{(1)},\psi^*)=0$. Observing $\overline{L}_K^{(1)}$ would be ideal, but $\overline{L}_k^{(1)}$ is observed only until a patient stops treatment or is lost to follow-up. For treated patients, IPCW-MNAR assumes
\begin{assu}\label{nuc} \emph{(No Unmeasured Confounding of the first treatment stop).}
\begin{equation*}
A_k\cip\overline{L}_K^{(1)}|\overline{L}_k,D_k=0,\overline{A}_{k-1}=\overline{1},C_{k}=0.
\end{equation*}
\end{assu}
Under No Unmeasured Confounding Assumption~\ref{nuc}, the prognosis of patients under treatment, $\overline{L}_K^{(1)}$, does not predict treatment given past observed information. Assumption~\ref{nuc} is a version of the usual Assumption of No Unmeasured Confounding. It cannot be tested, since $\overline{L}_K^{(1)}$ is not always observed. Subject matter experts should decide whether enough information has been collected in $\overline{L}_k$ for this assumption to be reasonable. Assumption~\ref{nuc} is used since patients who stop treatment will be represented by patients on treatment; for that to be reasonable they need to have the same prognosis under treatment.

For patients who were alive and on treatment at visit~$k$, IPCW-MNAR assumes 
\begin{assu}\label{MNAR1on}\emph{Missing Not At Random version 2: in care and on treatment}.
\begin{equation*}C_k\cip \overline{L}_K^{(1)}|\overline{L}_{k-1},D_k=0,\overline{A}_{k}=\overline{1},C_{k-1}=0.
\end{equation*}
\end{assu}
MNAR Assumption~\ref{MNAR1on} relaxes MAR Assumption~\ref{MAR} for patients on treatment: besides depending on $\overline{L}_{k-1}$ and $\overline{A}_{k-1}$, dropout at visit~$k$ may depend on $D_k$, whether a patient was alive at the time of visit~$k$, and the treatment $A_k$ at the time of their first missed visit.

For scenario~2, ``had all patients starting treatment remained in care and on treatment'', treatment information of patients in the outreach sample is not needed: one simply transfers the weight of all patients lost to follow-up and alive to patients in follow-up, alive, and on treatment.

Web Appendix~A describes IPCW-MNAR for scenario~2 in detail, using the same steps as for scenario~1.

\section{Simulation studies}\label{simulations}

The simulations compare unadjusted, IPCW under MAR, and IPCW-MNAR for scenario~1 when data are MNAR and when data are MAR. The three approaches are evaluated in terms of bias, Mean Squared Error, and variance.


\subsection{Simulation setup}

Datasets were generated to resemble the motivating data described in Section~\ref{motivation}. For each dataset, we simulated CD4 counts, treatment, death, and dropout status at each study visit, to induce either MNAR or MAR dropout. We randomly selected an outreach sample at each visit time among those lost to follow-up at that particular visit. Details of the simulation models are described in Web Appendix~B. 

We estimated survival-incorporated median CD4 count trajectories in three ways: 1.~naive unweighted analysis; 2.~IPCW under MAR as described in \cite{RRZ}; and 3.~the newly proposed IPCW-MNAR method. Correctly specified pooled logistic regression models were used to estimate the probabilities in equation~(\ref{weighteqn}), using traditional IPCW and using IPCW-MNAR. Two sample sizes were considered ($n=2,500$ and $n=25,000$), and four outreach proportions (5\%, 10\%, 15\%, and 20\%). 10,000 independent datasets were generated for each scenario.

\subsection{Simulation results}

\begin{figure}
\centering
\caption{\label{box:mnar} Simulation results for MNAR data, estimating the survival-incorporated median, $n=25,000$, and 10\% outreach.}
\scalebox{.95}{\includegraphics{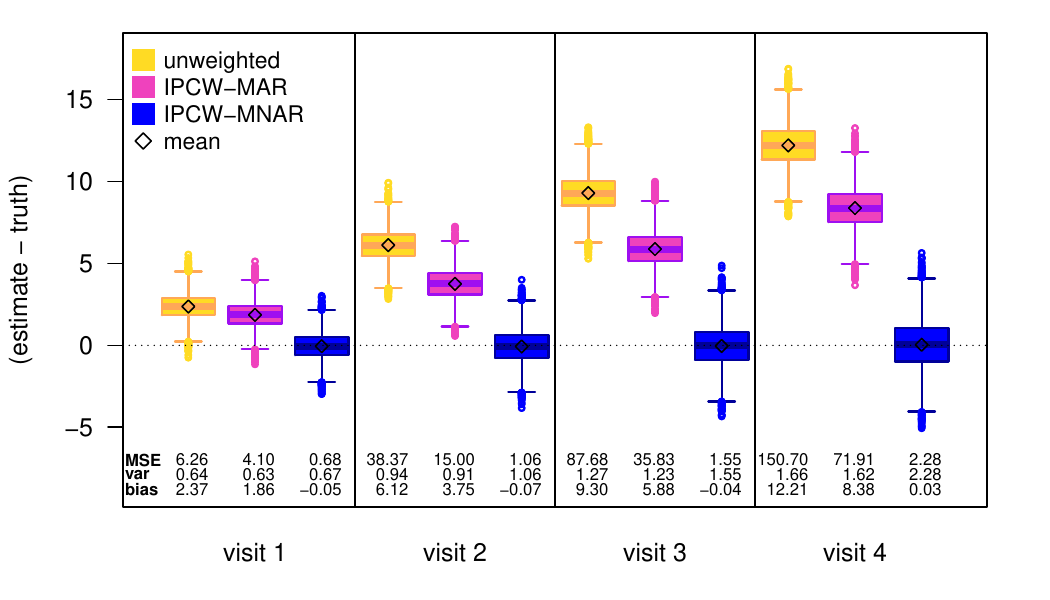}}\\
The boxes represent median and 25th-75th percentiles across the simulated datasets.\\
The whiskers extend to 1.5 times the IQR, and dots are outlying values beyond that.\\
Also displayed are the Mean Squared Error (MSE), variance (var), and bias of the estimators estimated based on the 10,000 simulated datasets.
\end{figure}

Figure~\ref{box:mnar} presents the results from the simulation scenario under MNAR with $n=25,000$ and 10\% outreach. Results for the other scenarios are presented in Web Appendix~B. Both the unweighted analysis and IPCW-MAR were biased upwards, although the bias was less for IPCW-MAR. As expected, when the data were generated as MNAR, only our proposed IPCW-MNAR approach provided accurate estimates of survival-incorporated median CD4 count trajectories.

\begin{center}
\begin{figure}
\caption{\label{box:mar} Simulation results for MAR data, estimating the survival-incorporated median, $n=25,000$, and 10\% outreach.}
\scalebox{.95}{\includegraphics{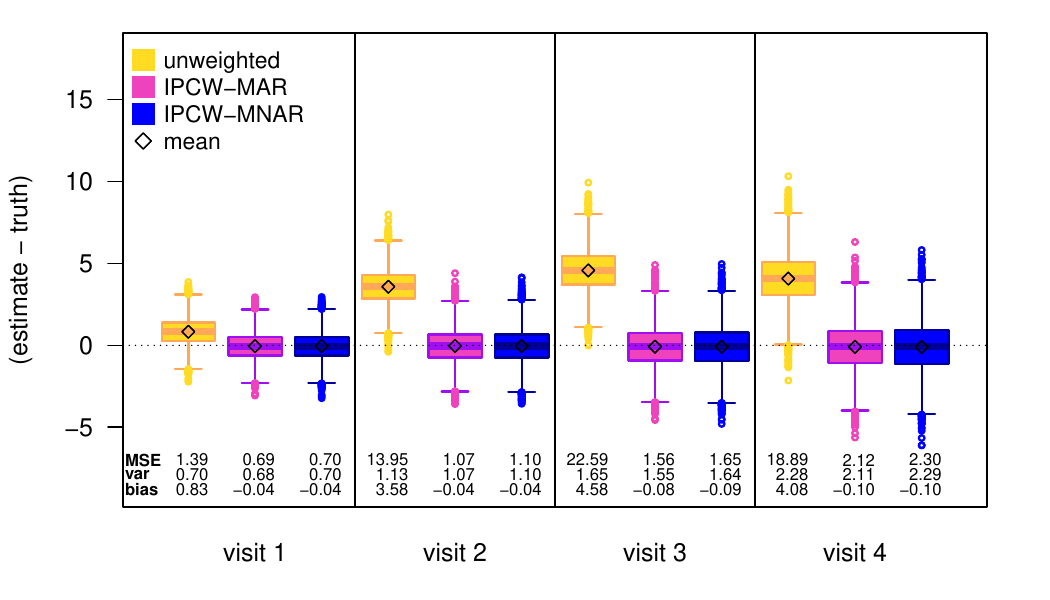}}\\
The boxes represent median and 25th-75th percentiles across the simulated datasets.\\
The whiskers extend to 1.5 times the IQR, and dots are outlying values beyond that.\\
Also displayed are the Mean Squared Error (MSE), variance (var), and bias of the estimators estimated based on the 10,000 simulated datasets.
\end{figure}
\end{center}

Figure~\ref{box:mar} presents the results when the data were generated as MAR. Both IPCW-MNAR and IPCW-MAR provided accurate trajectory estimates, while the unweighted analysis remained biased. IPCW-MNAR had more efficiency loss for smaller outreach proportions and at later study visits, but, overall, IPCW-MNAR demonstrated very little efficiency loss across both sample sizes and all four outreach proportions considered: relative efficiency ranged from $0.99$ (for  visit 1, $20\%$ outreach) to $0.83$ (visit 4, $5\%$ outreach), see Figure~B.1 in Web Appendix~B.

\section{CD4 counts in people living with HIV initiating ART in western Kenya}\label{application}

The characteristics of the AMPATH cohort are presented in Table~\ref{tab:baseline}. Table~\ref{tab:LTFU} presents patterns of dropout and mortality among patients on observation and in the outreach sample.

\begin{table}[h]
\caption{\label{tab:baseline}Demographic characteristics of the patient population at ART initiation. CD4 count obtained within 6 months prior and up to 2 weeks after ART start. WHO stage is the maximum stage up to 2 weeks after ART initiation.}
\begin{center}
\begin{tabular}{lr}
\hline
Patient characteristic at ART initiation & $n=25,260$\\
\hline
Female, n (\%)	& 16071 (63.6)\\
Age in years, median (IQR)  & 	37 (32 - 44)\\
CD4 cell count (cells/$\mu$L), median (IQR)	& 112 (49 - 180)\\
WHO stage, n (\%) & \\
\hspace*{2em}Stage 1-2 & 8915 (38.4) \\
\hspace*{2em}Stage 3-4 & 14284 (61.6) \\
Year of ART initiation, n (\%) & \\
\hspace*{2em}2004 & 2141 (8.5)\\
\hspace*{2em}2005 & 5725 (22.7)\\
\hspace*{2em}2006 & 8649 (34.2)\\
\hspace*{2em}2007 & 8458 (33.5)\\
\hspace*{2em}2008 &  287 (1.1)\\
\hline
\end{tabular}
\end{center}
\end{table}

\begin{table}[h]
\caption{\label{tab:LTFU}Loss to follow-up and patient outreach}
\begin{center}
\begin{tabular}{lr}
\hline
Patient status, n (\%)    & \\
\hline
Lost to follow-up	      & 7861 (31.1\%)\\
\hspace*{2em} Outreached  & 1089 (13.9\%)\\
\hspace*{4em} Found dead  & 283 out of 1089  (26.0\%)\\
On observation throughout & 17339 (68.9\%)\\
\hspace*{4em} Found dead  & 1719 out of 17339 (9.9\%)
\\
\hline
\end{tabular}
\end{center}
\end{table}
\noindent The disparity in death rates among patients on observation throughout (9.9\%) versus those successfully outreached (26.0\%) strongly suggests that the data are MNAR (\cite{Anetal2009}).

\subsection{Survival-incorporated median CD4 counts in people living with HIV initiating ART in western Kenya in scenario~1, had everyone been observed somehow}

In the USAID-AMPATH data, vital status information was collected in the outreach sample of patients lost to follow-up, but treatment status was not collected. Therefore, we perform a sensitivity analysis to estimate the survival-incorporated median CD4 count trajectory over time had everyone been observed somehow. For this analysis, we assume that the probability of being on treatment for patients lost to follow-up but alive is given by $\alpha$ times the probability of being on treatment for patients remaining on observation with the same past observed covariate and treatment history. As seen in Section~\ref{IPCWMNAR1}, by combining with the outreach data, this completely determines the IPCW-MNAR weights.

We vary the factor $\alpha$ to take values 0.2, 0.5 and 0.8. The choice of $\alpha=0.8$ is close to the proportion of patients who were on ART among patients lost to follow-up who were found to be alive through outreach in Uganda, estimated in \cite{GengP1} in the context of care and treatment access patterns. We suspect that the Uganda data are probably less compatible with the AMPATH setting, since AMPATH is the only care and treatment provider in a large portion of its catchment area. This is similar to the situation in rural Malawi, reported by \cite{MSF2012}, where many fewer patients engaged in care than in the Uganda setting, and a larger 
study in three East African countries (\cite{GengLancetHIV}). These latter two studies suggest that $\alpha$ is closer to 0.5. We therefore choose $\alpha=0.5$ for the primary analysis. 
We also consider $\alpha=0.2$, to address the (rather pessimistic) possibility that very few patients among those who are lost to follow-up continued care at another clinic.

Web Appendix~C describes the fit of the nuisance parameter models. 
The sum of the weights for scenario~1, $\alpha=0.5$, in interval~0 (unweighted)- interval~4 was 25,260, 25,284, 25,396, 25,385, and 25,491.

\begin{figure}
    \centering
    \includegraphics[width=1\linewidth]{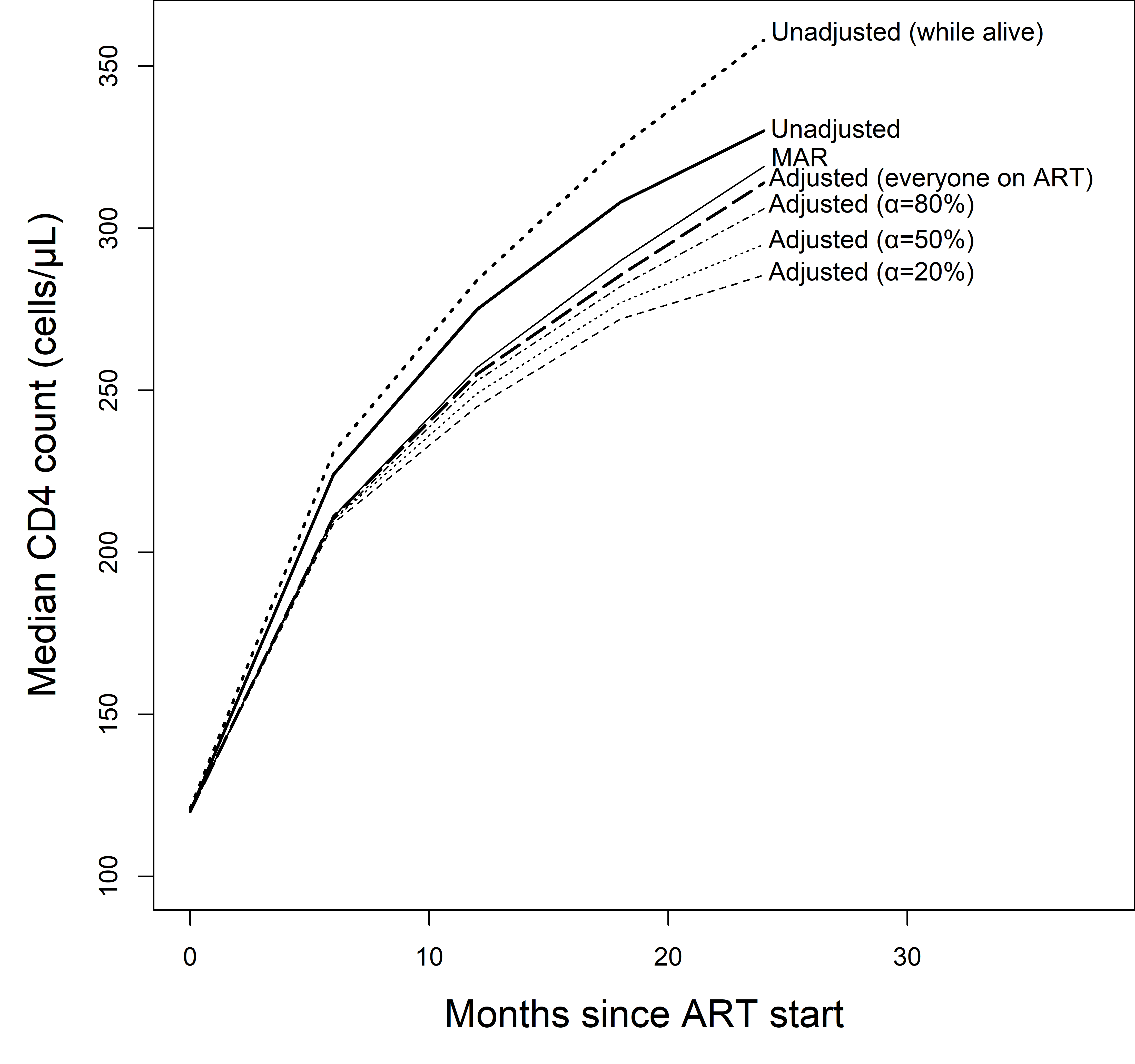}
    \caption{Estimated median CD4 count trajectories over time among PLHIV after ART initiation. Unadjusted medians in PLHIV alive and in observation (top dotted line); unadjusted survival-incorporated medians (thick solid line); survival-incorporated median assuming MAR (solid line); IPCW-MNAR had everyone remained in care and on treatment (Scenario 2; thick dashed line); IPCW-MNAR adjusted for selective dropout and ART access: $\alpha=80\%$, $50\%$, $20\%$: probability on ART among dropouts is $80\%$, $50\%$ and $20\%$ of that among those on observation  (Scenario 1; dashed lines).}
    \label{fig1}
\end{figure}

Figure~\ref{fig1} presents the estimated trajectories of the survival-incorporated median CD4 count over time had all outcomes been observed somehow. The adjusted estimates are interpreted as the CD4 count threshold so that 50\% of the cohort of people living with HIV initiating ART would have been alive with a CD4 count above the threshold, had everyone been observed somehow. The adjustment is, as expected, downward compared to the routinely reported simple median CD4 count of patients on observation (and alive). The deviation of the adjusted estimate from the unadjusted estimates grows with increasing time from ART initiation, and as the cumulative proportion of patients who are lost to follow-up increases. Both of these observations are plausible, because the sickest patients would be expected to have both higher rates of dropout and mortality and lower rates of access to treatment once discontinuing care at their current clinic. 

\subsection{Survival-incorporated median CD4 counts in people living with HIV initiating ART in western Kenya in scenario~2, had everyone remained in care and on treatment}

To address scenario~2, ``had everyone remained in care and on ART'', to be precise, we focus on the counterfactual scenario where everyone had at least one visit in each 6-month interval, and patients were on ART at least 80\% of the visits in each 6-month interval. As described in Section~\ref{on}, vital status is the only information needed in those outreached 
to estimate the survival-incorporated median CD4 count trajectory under scenario~2. We use the same predictors as for scenario~1 in the various prediction models. 

Web Appendix~D describes the fit of the nuisance parameter models. 
The sum of the weights for the various intervals for scenario~2, in interval~0 (unweighted)- interval~4, was 25,260, 25,288, 25,043, 25,557, and 25,729. 

Figure~\ref{fig1} presents the estimated survival-incorporated median CD4 count trajectory over time ``had everyone remained in care and on ART''. The adjusted estimates are interpreted as the CD4 count threshold so that 50\% of the cohort of people living with HIV initiating ART would have been alive with a CD4 count above the threshold, had everyone remained in care and on ART. As observed in Figure~\ref{fig1}, the adjusted survival-incorporated median under scenario~2 ``had everyone remained in care and on ART'' is lower than the raw median CD4 count but slightly higher than the estimates of the survival-incorporated median CD4 count under scenario~1, ``had everyone been observed somehow''. The estimates ``had everyone remained in care and on ART'' are only slightly higher in part because ART use was high for those in follow-up. The percentage of people who had not dropped out and were not on ART is around 5\% except in the first interval, where it was around 7\%. In these treatment programs, people often do not go to the clinic without receiving ART. 

\section{Discussion}\label{Discussion}

This article generalizes Inverse Probability of Censoring Weighting (IPCW), originally developed for settings with data that are Missing At Random (MAR), to settings where data are Missing Not At Random (MNAR). Under MAR, a common interpretation of IPCW is that the weight of patients who are lost to follow-up is distributed over patients with the same observed past who are still in follow-up. Alternatively, IPCW estimates how many patients who are lost to follow-up should be represented by each patient still on observation.

The proposed IPCW-MNAR exploits the availability of information obtained from a random subset of patients lost to follow-up who are located through outreach. Only minimal information is necessary, such as vital status and access to treatment among those found alive. Using the outreach data and data routinely obtained on patients under observation, IPCW-MNAR again estimates how many patients lost to follow-up should be represented by each patient still on observation when the missingness mechanism is MNAR. However, to determine the weights, IPCW-MNAR uses not only the past observed covariate and treatment information, but also survival and treatment at the time of the first missed visit.

Both counterfactual scenarios considered for the US setting in \cite{LokAIDS} are addressed. To estimate CD4 count trajectories over time in western Kenya under the counterfactual scenario where we would somehow have information on all PLHIV over the entire time range, IPCW-MNAR needs both the vital status and treatment status in the outreach sample. The reason: PLHIV lost to follow-up are more likely to be off ART than PLHIV with the same characteristics still in follow-up, as reported by~\cite{GengLancetHIV}. This is intuitively reasonable: for PLHIV who dropped out, we need to know how much of their weight has to be transferred to PLHIV on or off ART in the observed data. 

To estimate CD4 count trajectories over time in western Kenya under the counterfactual scenario where all PLHIV starting ART remained on ART, IPCW-MNAR needs only the vital status in the outreach sample: all weight transferred to those alive is transferred to PLHIV on observation and on ART.

%
To illustrate IPCW-MNAR, we analyzed data from a large cohort of people living with HIV initiating ART in western Kenya (Section~\ref{application}). We adjusted for the fact that people who were lost to follow-up were more likely to have died or be off ART than people in follow-up with the same observed characteristics. The results are both plausible and striking. Simply calculating the survival-incorporated median CD4 count after ART initiation in those who remain on observation overestimates the survival-incorporated median CD4 count, as seen when we take into account selective dropout, higher rates of mortality and lower rates of access to ART among people living with HIV who are lost to follow-up. Thus, the generally upbeat reports of strong response to ART in the resource-limited context (for example, \cite{KaraAIDS} and \cite{stringerJAMA}) may be substantially overstated. The simple (survival-incorporated) median overestimates results for even the most optimistic scenario~2, had everyone remained in care and on ART.

The estimates of survival-incorporated median CD4 counts under scenario~2, while lower than the usual unadjusted medians, are still higher than those resulting from realistic scenarios where treatment access after discontinuation from care is decreased by 50\% or more, as one would expect in many resource-limited settings.

A limitation of IPCW-MNAR is its assumption that patients who discontinued from care have the same prognosis as similar patients in care with the same treatment status at the time of the first missed visit. 
It is not unreasonable to imagine that disease progression and later ART access is worse among patients who discontinue care (even given their observed treatment and covariate history), leading to higher rates of mortality and discontinuation from care in the future (see~\cite{GengLancetHIV}). 
93\%-95\% of those in this care and treatment program are on ART. Thus, although IPCW-MNAR is likely to lead to less bias compared to IPCW assuming MAR, there are likely additional biases leading to our analyses being still too optimistic, particularly as time from ART initiation increases.  

Most databases do not have outreach data. Using the results of the current paper, sensitivity analyses can be performed when loss to follow-up may be MNAR. One can multiply the probability of death in patients under observation by an inflation factor to reflect the higher mortality rates in patients who have been lost to follow-up. This is similar to the sensitivity analyses we performed with respect to ART access among dropouts in the absence of such information in the outreach sample. A similar idea was used by \cite{BrinkhofP1} using plausible values for the factor $\alpha$ elicited from the literature as the ratio of mortality and treatment access rates among patients on and off observation.   These factors can also be estimated from systematic reviews (e.g., \cite{EggerNomogramPM}, \cite{ZurcherTMIH}).

In conclusion, IPCW for MAR data can be generalized for MNAR data if outreach data are available. We have derived point estimates that are, under regularity conditions, consistent and asymptotically normal. Taking MNAR into account is especially important in the resource-limited context, where loss to follow-up can be highly informative. Outreach programs are essential to identify and quantify informative loss to follow-up, and our methods provide an approach to adjust for this issue. The revised estimates provide a more realistic picture of the combined effectiveness of care and treatment programs in resource-limited settings, which is useful for policy and decision makers.

\section*{Software and Data Availability}

All simulations were run in R 3.5.0 on the Odyssey cluster supported by the FAS Division of Science, Research Computing Group at Harvard University. R code is available at \texttt{https://github.com/djrabideau/ipcw-mnar}. The data can be requested from the senior author (CTY). STATA was used for all analyses in the application sections.

\section*{Acknowledgments}

We gratefully thank the patients, staff and researchers in the AMPATH study. This work was supported in part by NSF DMS 1854934 to Judith J.~Lok, AI069911 to Constantin T.~Yiannoutsos, AIDS training grant at HSPH Biostatistics NIH/NIAID: T32AI007358, and NIH/NIAID award UM1 AI068634.

\addcontentsline{toc}{chapter}{Bibliography}
\bibliographystyle{biom} \bibliography{mnar_v1}

\end{document}